\documentclass[aps,pra,reprint,floatfix,superscriptaddress,longbibliography]{revtex4-2}
\usepackage[T1]{fontenc}
\usepackage{lmodern}
\usepackage{amsmath,amssymb,bm,mathtools}
\usepackage{graphicx}
\usepackage{hyperref}
\usepackage{xcolor}
\usepackage{booktabs}
\usepackage{array}
\usepackage{needspace}
\hypersetup{colorlinks=true,linkcolor=blue,citecolor=blue,urlcolor=blue}
\graphicspath{{./}}
\begin{document}
\title{Directional Quasi-Phase-Matched Mode Conversion in Complex-Modulated Coupled Waveguides}
\author{Darius Gailevicius}
\affiliation{Vilnius University, Faculty of Physics, Laser Research Center, Sauletekio Ave. 10, Vilnius, Lithuania}
\author{Indre Meskelaite}
\affiliation{Vilnius University, Faculty of Physics, Laser Research Center, Sauletekio Ave. 10, Vilnius, Lithuania}
\author{Chun-Yu Cho}
\affiliation{Department of Electro Optical Engineering, National United University, 2 Lienda, Miaoli 36063, Taiwan, R.O.C.}
\author{Kestutis Staliunas}
\affiliation{Vilnius University, Faculty of Physics, Laser Research Center, Sauletekio Ave. 10, Vilnius, Lithuania}
\affiliation{UPC, Departament de F\'isica, Rambla Sant Nebridi 22, 08222 Terrassa (Barcelona), Spain}
\affiliation{ICREA, Passeig Lluis Companys 23, 08010 Barcelona, Spain}
\date{December 2026}

\begin{abstract}
We study directional quasi-phase-matched mode conversion between two waveguides with different propagation constants, coupled through a periodically modulated complex interface. The phase shift between refractive-index and gain--loss modulations controls the two resonant coupling channels and hence the direction of conversion. We compare the original coupled-mode equations with a Floquet truncation and a simple resonant two-mode reduction. The predicted effect is then tested by wide-angle beam-propagation simulations. For a semiconductor waveguide coupler of about 3~mm length, the calculated directional contrast can reach about 40~dB. The effect concerns co-propagating modes and does not violate Lorentz reciprocity, rather, they represent a sort of catalyzed amplification behavior depending on the injection port.
\end{abstract}
\maketitle

\section{Introduction}
Coupled waveguides provide a basic platform for optical mode conversion and coherent beam management \cite{Yariv1973,Haus1991,Marcuse1991,Kogelnik1975}. When the propagation constants of the coupled modes differ substantially, evanescent overlap alone gives insufficient coupling and hence inefficient energy transfer. A longitudinal modulation can supply the missing wave number and make the conversion more efficient. The term quasi-phase matching (QPM) was primarily introduced for nonlinear frequency conversion, mainly for $\chi^{(2)}$ processes, but it is also used for $\chi^{(3)}$ interactions \cite{Armstrong1962,Shen1984,Fejer1992,Saleh2018}. The same phase-mismatch compensation applies to linear mode conversion as well, usually described as grating-assisted coupling, as in long-period fiber gratings and waveguide couplers \cite{Vengsarkar1996,Hovik2020}. Here we use the term QPM in this broader sense: the longitudinal modulation supplies $q\simeq|\beta_A-\beta_B|$, although the interaction remains linear. A real-valued modulation has equally strong Fourier components at $+q$ and $-q$, corresponding to equivalent resonant conversion channels. A complex modulation, combining refractive-index and gain--loss variations, can make these components unequal or even cancel one of them. This is the physical basis of \emph{directional} conversion between the co-propagating modes with different propagation wavenumbers.

Complex-valued optical potentials have long been explored in non-Hermitian and parity--time-symmetric optics \cite{Bender1998,ElGanainy2018,Feng2017,Ozdemir2019,Miri2019,Ruter2010,Longhi2018}, including one-sided scattering from complex modulations \cite{Lin2011,Feng2013,Longhi2015}. We note that asymmetric transfer between co-propagating modes does not, by itself, break Lorentz reciprocity. The phenomenon is different from magneto-optical or time-dependent isolation schemes \cite{Levy2002,Yu2009,Fang2012,Estep2014,Lira2012}. A stationary scalar complex-index structure can provide unequal forward modal transfer while remaining reciprocal \cite{Jalas2013}.

Previous studies have proposed and demonstrated non-Hermitian mode cleaning in modulated waveguides and multimode fibers using the discussed effect of unidirectional mode coupling \cite{AkhterPRL2023,AkhterNano2024,AkhterAPL2024}. Related modal selection and exceptional-point phenomena occur in resonators and photonic lattices \cite{Peng2014,Hodaei2014,Lee2016,Weimann2017,Schomerus2013,Ge2013}. A more general description of unidirectional coupling in QPM normal forms, including the optimization away from the nominal exceptional point, has been given in Ref.~\cite{StaliunasPRA2026}.

Here we consider perhaps the simplest spatial realization of this principle: two waveguides with different propagation constants and a periodically modulated (in longitudinal direction) coupling interface. The local coupling is symmetric, yet there are two resonant conversion channels, $A\to B$ and $B\to A$. They arise from the $+q$ and $-q$ Fourier components of the same complex modulation. In general these components are different, and one can even vanish. Thus, by ``two channels'' we mean two resonant conversion processes, not two additional guided modes. This simple picture makes it possible to see which part of the directionality follows directly from QPM, before considering the details of a physical waveguide.

Our main purpose is to examine how accurately this two-channel picture works in a specific structure. We derive the full Floquet system and its resonant reduction, compare them with direct coupled-mode integration, and finally test the main conclusions in a spatially resolved semiconductor coupler. This comparison reveals diagonal modulation of each individual mode and a weaker contribution from nonguided transverse states. These corrections change the absolute output power quantitatively, but not the basic directional mechanism.

The article is organized as follows. Section II introduces the complex-modulated coupler model. Section III derives its Floquet representation, followed in Sec. IV by the resonant two-mode reduction and the exceptional-point limit. Section V compares the analytical approximations with direct coupled-mode integration. Section VI presents the wide-angle Beam Propagation Method (BPM) results; Sec. VII discusses the physical implications and presents summary and conclusions.

\section{Physical configuration and two-mode equations}
\begin{figure}[!t]
\centering
\includegraphics[width=.80\columnwidth]{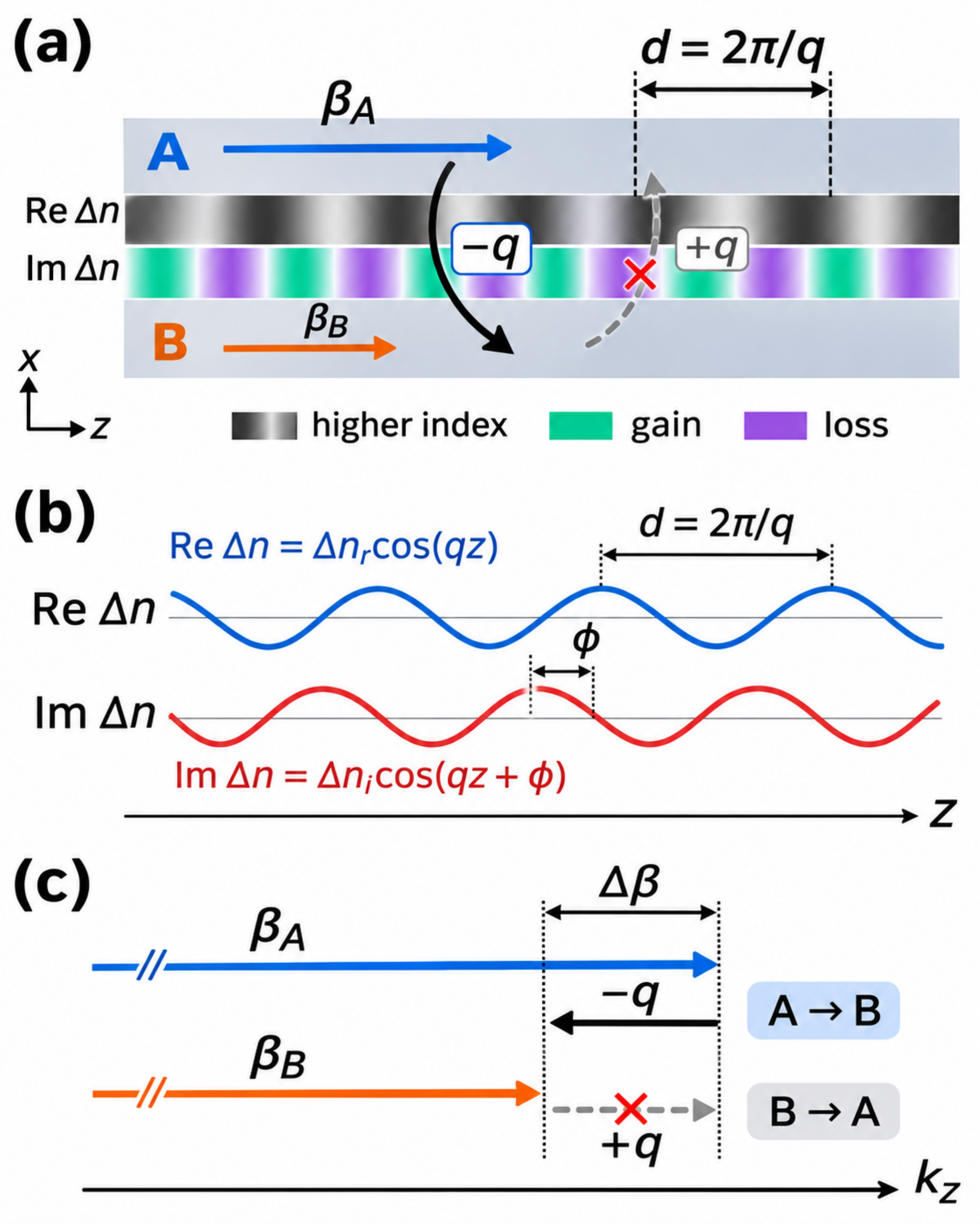}
\caption{Directional QPM between two waveguides with different propagation constants: (a) modes with propagation constants $\beta_A$ and $\beta_B$ coupled through a longitudinally modulated interface; (b) real-index and gain--loss modulations with a generic relative phase $\phi$; the sketch illustrates the phase shift but does not imply a fixed value. For $m_i=m_r$, the choice $\phi=\pi/2$ selects the $A\to B$ resonant channel for $q\simeq\Delta\beta>0$. Panel (c) shows the corresponding momentum-space picture. The drawings are schematic.}
\label{fig:scheme}
\end{figure}

We consider two weakly interacting, co-propagating modes with amplitudes $A(z)$ and $B(z)$ and propagation constant mismatch $\Delta\beta=\beta_A-\beta_B$. In the frame of their average propagation constant  $(\beta_A+\beta_B)/2$, a minimal reciprocal coupled-mode model reads:
\begin{equation}
 i\frac{d}{dz}\begin{pmatrix} A\\B \end{pmatrix}=
 \begin{pmatrix}-\Delta\beta/2&m(z)\\m(z)&\Delta\beta/2\end{pmatrix}
 \begin{pmatrix} A\\B \end{pmatrix}.
 \label{eq:original}
\end{equation}
The local coupling is assumed to be longitudinally modulated:
\begin{equation}
 m(z)=m_0+m_r\cos(qz)+i m_i\cos(qz+\phi),
 \label{eq:modulation}
\end{equation}
where $m_0$ is the homogeneous part of evanescent coupling, $m_r$ and $m_i$ are the modulation quadratures, $q$ is the modulation wave number, and $\phi$ is their relative phase. All parameters in this coupled-mode model are expressed in normalized units.

For a scalar complex-index perturbation the local coupling matrix is symmetric, $H_{AB}(z)=H_{BA}(z)$. Nevertheless, the accumulated transfer amplitudes can be also unequal, as the coupling and mismatch terms generally do not commute at different $z$. 

The two complex Fourier components of the modulation are:
\begin{equation}
\begin{aligned}
m(z)&=m_0+m_+e^{iqz}+m_-e^{-iqz},\\
m_\pm&=\frac{m_r+i m_i e^{\pm i\phi}}{2}.
\end{aligned}
 \label{eq:coefficients}
\end{equation}
They provide a useful relation:
\begin{equation}
 m_+m_-=\frac{m_r^2-m_i^2+2i m_r m_i\cos\phi}{4}.
 \label{eq:product}
\end{equation}
For a real-valued modulation, $m_+=m_-=m_r/2$. For balanced index and gain--loss modulation, $m_i=m_r$, the choice $\phi=\pi/2$ gives $m_+=0$ and $m_-=m_r$, whereas $\phi=3\pi/2$ interchanges the two harmonics. Near the QPM resonance $q\simeq\Delta\beta$, each harmonic addresses a different conversion channel. One of them can be canceled, which is the physical basis of directional QPM. In the resonant approximation, $m_-$ drives the $A\to B$ conversion, whereas $m_+$ drives $B\to A$. The phase $\phi$ therefore controls the conversion direction without changing the mean index or the magnitude of the modulations. Since the coupling is complex, the total modal power $|A|^2+|B|^2$ is generally not conserved.

\begin{figure*}[!t]
\centering
\scalebox{0.85}[1]{%
  \includegraphics[width=.78\textwidth]{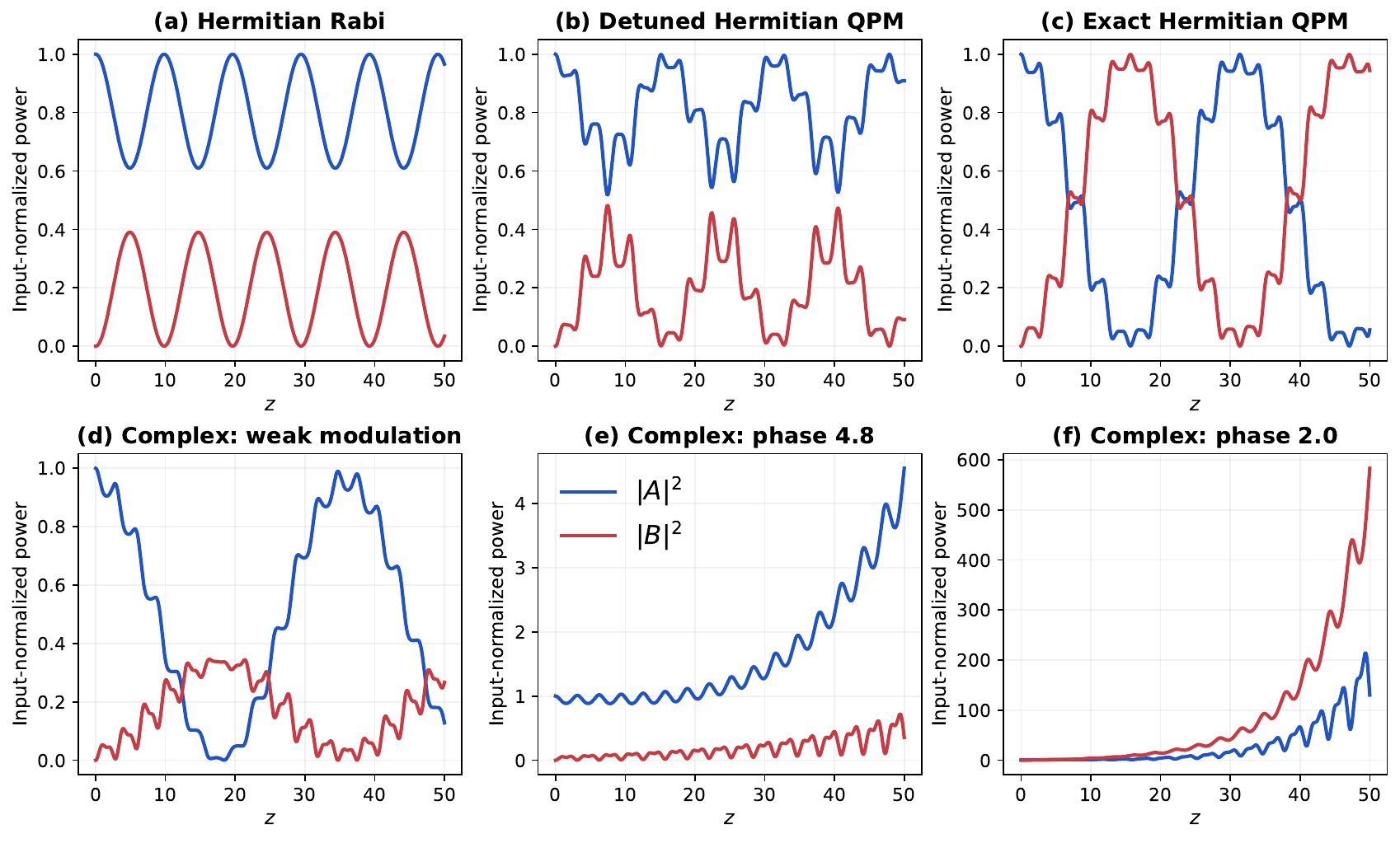}%
}
\caption{Direct integration of Eq.~\eqref{eq:original} for $A(0)=1$, $B(0)=0$ and $0\le z\le50$. The panels illustrate (a) Rabi oscillations due to (off-resonant) homogeneous coupling; (b) competing homogeneous and detuned QPM coupling; (c) resonant QPM; (d) nonzero imaginary part of the interface modulation; (e,f) strong phase-dependent gain for balanced real and imaginary modulations. All parameters are dimensionless, with $m_0=0.2$ throughout: (a) $m_r=m_i=0$, $\Delta\beta=0.5$; (b) $m_r=0.2$, $m_i=0$, $\Delta\beta=2$, $q=1.7$; (c) as in (b), but $q=2$; (d) $m_r=0.2$, $m_i=0.1$, $\Delta\beta=q=2$, $\phi=4.7$; (e,f) $m_r=m_i=0.2$, $\Delta\beta=q=2$, with $\phi=4.8$ and $2.0$, respectively. Unless specified, $q=2$ and $\phi=0$. The input-normalized powers $|A|^2$ (blue) and $|B|^2$ (red) are plotted with panel-dependent vertical ranges.}
\label{fig:cmtclean}
\end{figure*}

\section{Floquet expansion and four-harmonic reduction}
We apply the Floquet expansion to the two periodically coupled modes \cite{Shirley1965}:
\begin{equation}
\begin{pmatrix}A(z)\\B(z)\end{pmatrix}
=e^{-i\mu z}\sum_{n=-\infty}^{\infty}
\begin{pmatrix}a_n\\b_n\end{pmatrix}e^{inqz},
\label{eq:fullfloquet}
\end{equation}
where $\mu$ is the quasipropagation constant. Substitution into Eq.~\eqref{eq:original} gives
\begin{subequations}\label{eq:infinitefloquet}
\begin{align}
(\mu-nq)a_n&=-\frac{\Delta\beta}{2}a_n+m_0 b_n
                 +m_+b_{n-1}+m_-b_{n+1},\\
(\mu-nq)b_n&=\frac{\Delta\beta}{2}b_n+m_0 a_n
                 +m_+a_{n-1}+m_-a_{n+1}.
\end{align}
\end{subequations}
The periodic coupling connects neighboring Fourier harmonics of A and B, while $m_0$ couples amplitudes within the same harmonic. Close to $q=\Delta\beta$, one can truncate the infinite chain into the four amplitudes $(a_0,a_1,b_0,b_{-1})^\mathsf T$, which gives:
\begin{equation}
H_F^{(4)}=\begin{pmatrix}
-\Delta\beta/2&0&m_0&m_+\\
0&q-\Delta\beta/2&m_+&0\\
m_0&m_-&\Delta\beta/2&0\\
m_-&0&0&\Delta\beta/2-q
\end{pmatrix}.
\label{eq:fourmatrix}
\end{equation}
The four-harmonic model is a truncation of the Floquet expansion, not a model of four physical guided modes. The pairs $(a_0,b_{-1})$ and $(a_1,b_0)$ represent the same QPM resonance in adjacent Floquet zones. Retaining $-N\le n\le N$ gives $2(2N+1)$ amplitudes. Convergence is checked by increasing $N$ and comparing the resulting propagation with direct integration of Eq.~\eqref{eq:original}.

\section{Resonant two-mode reduction}
\subsection{Effective Hamiltonian}
Near the QPM resonance, we introduce the small detuning $\delta=q-\Delta\beta$. In the uncoupled Floquet ladder, $a_0$ and $b_{-1}$ have diagonal quasipropagation constants $-\Delta\beta/2$ and $\Delta\beta/2-q$, respectively. Their separation is $-\delta$, so they are nearly degenerate when $q\simeq\Delta\beta$. The remaining harmonics are separated from this pair by frequencies of order $q$ or $\Delta\beta$. If $|m_0|,|m_\pm|\ll |q|,|\Delta\beta|$ and $|\delta|$ is of the order of the resonant coupling or smaller, these off-resonant amplitudes can be eliminated to the leading order. Their feedback is of relative order $m/q$ (and modifies the effective Hamiltonian by terms of order $m^2/q$, with $m$ representing a typical coupling amplitude). Retaining only the nearly degenerate pair gives the $2\times2$ block
\begin{equation}
 i\frac{d}{dz}\begin{pmatrix}a_0\\b_{-1}\end{pmatrix}
 =\begin{pmatrix}-\Delta\beta/2&m_+\\m_-&\Delta\beta/2-q\end{pmatrix}
 \begin{pmatrix}a_0\\b_{-1}\end{pmatrix}.
 \label{eq:block}
\end{equation}
The common phase substitution $(a_0,b_{-1})^{\mathsf T}=e^{iqz/2}(a,b)^{\mathsf T}$ removes the mean diagonal term, yielding
\begin{equation}
 i\frac{d}{dz}\begin{pmatrix}a\\b\end{pmatrix}
 =H_{\mathrm{eff}}\begin{pmatrix}a\\b\end{pmatrix},\qquad
 H_{\mathrm{eff}}=\begin{pmatrix}\delta/2&m_+\\m_-&-\delta/2\end{pmatrix}.
 \label{eq:heff}
\end{equation}
This reduced Hamiltonian is thus a leading-order resonant approximation, not an exact elimination of the other harmonics; its asymmetric off-diagonal elements are the Fourier coefficients of the original \emph{symmetric} longitudinal coupling.

\begin{figure}[!t]
\centering
\includegraphics[width=.99\columnwidth]{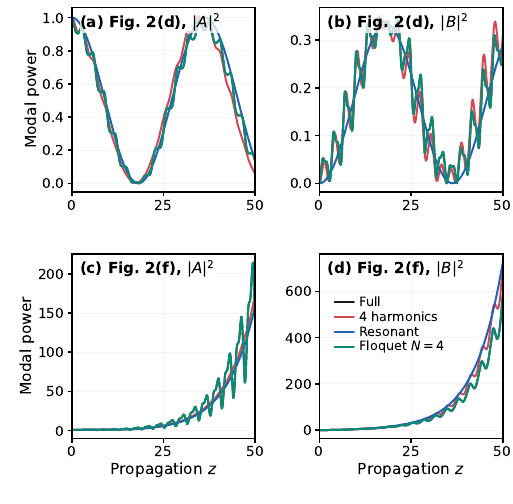}
\caption{Comparison of the original coupled-mode equations [Eq.~\eqref{eq:original}, black], the four-harmonic truncation [Eq.~\eqref{eq:fourmatrix}, red], the resonant two-mode reduction [Eq.~\eqref{eq:heff}, blue], and the $N=4$ Floquet expansion [Eq.~\eqref{eq:infinitefloquet}, green]. Panels (a,b) correspond to Fig.~\ref{fig:cmtclean}(d) and (c,d) to Fig.~\ref{fig:cmtclean}(f), with identical parameters and unit $A$-mode input. The black and green curves nearly coincide. The output modal powers are not renormalized.}
\label{fig:benchmark}
\end{figure}

\begin{figure}[!t]
\centering
\includegraphics[width=.80\columnwidth]{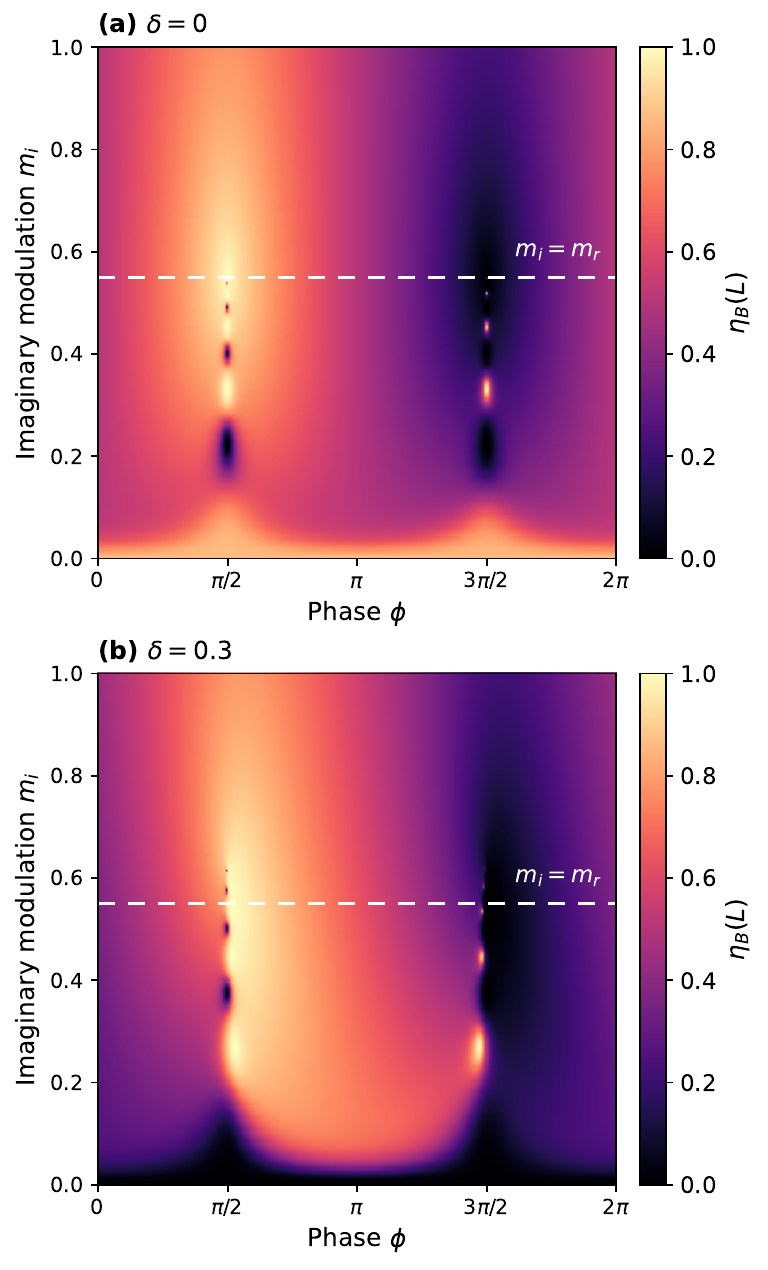}
\caption{Resonant two-mode model [Eq.~\eqref{eq:heff}]: fraction of the output power in mode $B$, $\eta_B(L)$, for a unit $A$-mode input. (a) Exact QPM, $\delta=0$; (b) finite detuning, $\delta=0.3$. In both panels $m_0=0$, $m_r=0.55$, $L=50$, $0\le m_i\le1$, and $0\le\phi\le2\pi$. The horizontal white dashed line marks $m_i=m_r$.}
\label{fig:resonantmaps}
\end{figure}

\subsection{Eigenvalue splitting and exceptional points}
The resonant reduction neglects the static coupling $m_0$ and nonresonant Fourier orders, retaining the essential QPM mechanism.

For a purely real-valued longitudinal modulation, $m_i=0$, the two Fourier components coincide, $m_+=m_-=m_r/2$, and the effective Hamiltonian is Hermitian. Its eigenvalues are
\begin{equation}
 \lambda_\pm=\pm\frac12\sqrt{\delta^2+m_r^2},
 \label{eq:hermitian_eig}
\end{equation}
which produce symmetric Rabi-like oscillations. At exact QPM, $\delta=0$, the eigenvalues reduce to $\pm\sqrt{m_+m_-}$, even for complex-valued modulation. The complex value of $m_+m_-$ determines whether propagation is primarily oscillatory, exponentially growing or decaying, or a combination of these regimes. The asymmetry $m_+\neq m_-$ alone is not sufficient to specify the rate of amplification: both the product and the detuning enter the eigenvalues.

An exceptional point (EP) occurs when the eigenvalues and eigenvectors coalesce, $\delta^2/4+m_+m_-=0$. At resonance, $\delta=0$, and for $m_i=m_r$, these are precisely the points $\phi=\pi/2$ and $3\pi/2$. At nonzero detuning, canceling one Fourier harmonic does not necessarily produce an EP. More generally, the spectral EP condition and the phase optimizing finite-length transfer are distinct: the latter depends on both $\Omega$ and the selected conversion observable \cite{StaliunasPRA2026}.

\subsection{Exact propagator and directional conversion}
Since $H_{\mathrm{eff}}^2=\Omega^2 I$, where $I$ is the identity matrix,
\begin{equation}
 \Omega^2=\frac{\delta^2}{4}+m_+m_-,
 \label{eq:Omega}
\end{equation}
its propagator is explicitly
\begin{equation}
 U_{\mathrm{eff}}(z)=I\cos(\Omega z)-i\frac{H_{\mathrm{eff}}}{\Omega}\sin(\Omega z),
 \label{eq:propagator}
\end{equation}
where $\sin(\Omega z)/\Omega\to z$ at $\Omega\to0$. For unit excitation in either input mode, the cross-mode output powers are
\begin{subequations}\label{eq:crosspowers}
\begin{align}
 T_{B\leftarrow A}(z)&=|m_-|^2\left|\frac{\sin(\Omega z)}{\Omega}\right|^2,\\
 T_{A\leftarrow B}(z)&=|m_+|^2\left|\frac{\sin(\Omega z)}{\Omega}\right|^2.
\end{align}
\end{subequations}
When both transferred powers are nonzero, their ratio is
\begin{equation}
 \frac{T_{B\leftarrow A}}{T_{A\leftarrow B}}=\frac{|m_-|^2}{|m_+|^2}.
 \label{eq:contrast}
\end{equation}
The ratio in Eq.~\eqref{eq:contrast} reflects the asymmetry of the two resonant Fourier channels. It is not a formula for the absolute transferred power, which also depends on the common factor $|\sin(\Omega L)/\Omega|^2$. Consequently, maximizing directional contrast and maximizing transferred power are separate design questions, especially away from exact resonance. A large directionality ratio can arise just because one conversion channel is almost zero; it does not guarantee a large output in the other channel. To obtain meaningful transfer, the coupling must extend over a sufficient length. The detuning and the propagation length determine this second part of the problem.

For equal real and imaginary modulation amplitudes, $m_i=m_r$, at $\phi=\pi/2$ one has $m_+=0$ and $m_-=m_r$. At exact resonance, $\delta=0$, the matrix becomes nilpotent, $H_{\mathrm{eff}}^2=0$, and
\begin{equation}
 U_{\mathrm{eff}}(z)=\begin{pmatrix}1&0\\-i m_r z&1\end{pmatrix}.
 \label{eq:ep}
\end{equation}
An $A$-mode input is converted into $B$ with $T_{B\leftarrow A}=|m_r z|^2$, while the opposite transfer vanishes. This algebraic growth is the Jordan-block signature of the EP, not an exponential gain law. At $\phi=3\pi/2$ the favored and suppressed directions are exchanged. Static coupling $m_0$ and nonresonant harmonics restore a small residual transfer, as the full calculations show.

Since $m(z)$ is complex, $|A|^2+|B|^2$ is generally not conserved, and the transferred powers can exceed the unit input. Unequal forward conversion coefficients do not violate Lorentz reciprocity: reciprocity interchanges the source and detector ports, including propagation direction, rather than merely exchanging two co-propagating input modes \cite{Jalas2013}.

\section{Numerical coupled-mode dynamics}
\subsection{Direct propagation and Floquet convergence}
Figure~\ref{fig:cmtclean} illustrates a passage from an ordinary Hermitian beating [panel (a)] to detuned and resonant QPM [panels (b,c)]. Complex-valued index and gain--loss modulation then changes both the modal distribution and the net amplification [panels (d--f)]. In particular, panels (e) and (f) have identical coupling amplitudes and mismatch: changing only the relative phase $\phi$ gives qualitatively different propagation, which changes the character of interference between the resonant coupling channels. 

Figure~\ref{fig:benchmark} compares the full system [Eq.~\eqref{eq:original}], its four-harmonic truncation [Eq.~\eqref{eq:fourmatrix}], the resonant two-mode approximation [Eq.~\eqref{eq:heff}], and the $N=4$ Floquet expansion [Eq.~\eqref{eq:infinitefloquet}] for the same parameters. All models reproduce the main trends, however the simpler truncations are not always quantitatively accurate. In particular, off-resonant harmonics become important when amplification accumulates over a long propagation length. 

\subsection{Phase-dependent conversion}
In the resonant approximation, we analytically obtain the output fraction in mode $B$ for a unit input in mode $A$:
\begin{equation}
\eta_B(L)=\frac{|b(L)|^2}{|a(L)|^2+|b(L)|^2},\qquad a(0)=1,\quad b(0)=0.
\label{eq:etamap}
\end{equation}
The amplitudes follow from Eq.~\eqref{eq:propagator}:
\begin{subequations}\label{eq:map_solution}
\begin{align}
a(L)&=\cos(\Omega L)-i\frac{\delta}{2}\frac{\sin(\Omega L)}{\Omega},\\
b(L)&=-im_-\frac{\sin(\Omega L)}{\Omega}.
\end{align}
\end{subequations}
The maps in Fig.~\ref{fig:resonantmaps} show phase-controlled conversion at exact QPM and at finite detuning. Dark regions near $\phi=3\pi/2$ arise because the $A\to B$ coefficient $m_-$ approaches zero. The opposite direction is favored near $\phi=\pi/2$. Since $\eta_B$ is a \emph{fraction} of the output rather than its absolute power, bright regions do not necessarily correspond to maximum optical amplification. Detuning changes the finite-length conversion pattern, but not the Fourier-channel cancellation condition.

\section{Spatial validation by wide-angle BPM}
\begin{figure*}[!b]
\centering
\includegraphics[width=.74\textwidth]{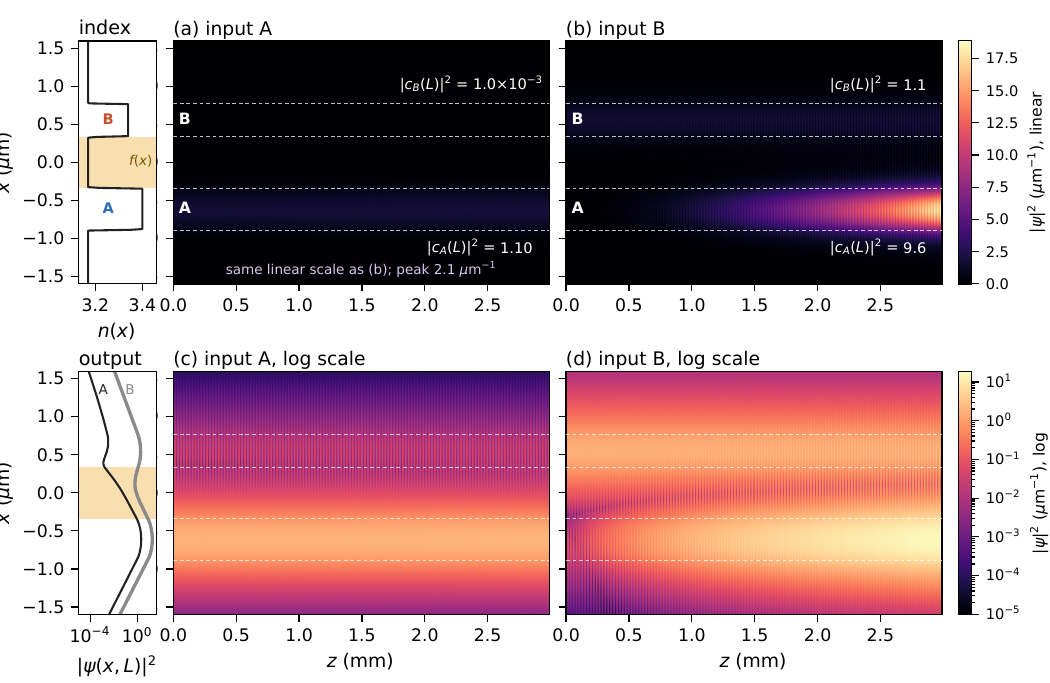}
\caption{Spatial fields of the complex-modulated semiconductor coupler at $\phi=3\pi/2$: (a,b) linear and (c,d) logarithmic intensity scales for input in waveguide $A$ and $B$, respectively, as obtained by  the wide-angle BPM simulation. The left panels show the original transverse refractive-index profile $n(x)$, including the gap modulation mask $f(x)$, and the calculated output transverse intensity, respectively. Parameters: $\lambda=1.55~\mu$m; $n_b=3.17$, $n_A=3.40$, $n_B=3.34$; lateral widths $w_A=550$~nm, $w_B=432.5$~nm; intercore gap $676$~nm; $\Delta n_r=\Delta n_i=4.81\times10^{-3}$ (local gain/loss amplitude $390~\mathrm{cm}^{-1}$); $q=0.27117~\mu\mathrm m^{-1}$, $d=23.17~\mu$m, and $L=129d=2.989$~mm. The one-dimensional calculation resolves the transverse widths and refractive indices; a common out-of-plane ridge depth is not represented.}
\label{fig:paraxialfield}
\end{figure*}

\begin{figure*}[!b]
\centering
\includegraphics[width=.715\textwidth]{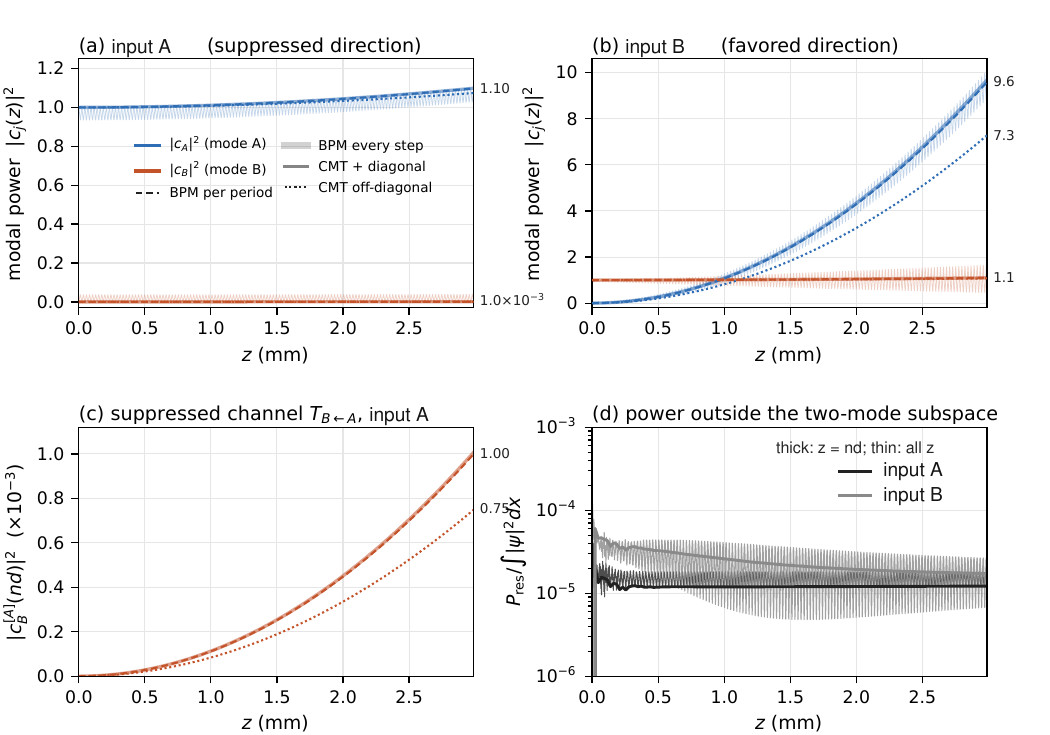}
\caption{Modal powers, as obtained by the wide-angle BPM calculations and coupled-mode calculations for $\phi=3\pi/2$. (a,b) Both input conditions; (c) enlarged suppressed transfer $A\to B$; (d) power outside the selected guided-mode subspace. The corrected two-mode system [Eq.~\eqref{eq:general2}] is compared with the off-diagonal model [Eq.~\eqref{eq:original}]. Other parameters are those of Fig.~\ref{fig:paraxialfield}.}
\label{fig:paraxialpower}
\end{figure*}

To validate the coupled-mode description results in a spatially resolved waveguide structure, we employ the scalar wide-angle Beam Propagation Method (BPM) \cite{FeitFleck1978,Scarmozzino2000,Hadley1992}. The calculation is performed at a fixed optical wavelength and retains only forward propagation, consistently with the co-propagating modes considered in the analytical model. We selected this approach for the present millimeter-scale coupler, where the longitudinal index modulation drives resonant conversion between guided modes. Unlike the two-mode description, BPM resolves the exact transverse field distributions and accounts for the coupling to nonguided transverse states. The calculation thus tests the directional conversion mechanism using dimensional waveguide parameters, within a scalar, linear-gain approximation.

In the coupled-mode theory, the principal dimensionless scale is the accumulated resonant coupling $mL$. In the BPM structure, the modulation strength and length were chosen to give an accumulated coupling of the same order. The exact values of $mL$ are not identical in the theoretical and BPM examples, nor are the output powers expected to coincide once diagonal modulation and other spatial effects are included.

\subsection{Waveguide geometry and projection}
We model two semiconductor waveguides of different propagation constants (specifically due to different lateral widths). The gap between them is subject to longitudinal complex refraction index modulation. The forward field is propagated solving the wide-angle BPM equation
\begin{equation}
\frac{\partial\psi}{\partial z}=i\bigl[\partial_x^2+k_0^2 n^2(x,z)\bigr]^{1/2}\psi,
\qquad k_0=\frac{2\pi}{\lambda},
\label{eq:paraxial}
\end{equation}
which retains the square-root dispersion of the scalar forward propagation branch \cite{CamposMartinez2003}. Unlike the usual paraxial approximation, which replaces this relation by its quadratic expansion in transverse wave number, the wide-angle form keeps the nonparabolic dependence (a half-circle). For a longitudinally varying index, Eq.~\eqref{eq:paraxial} is a one-way approximation to the scalar Helmholtz equation, neglecting backward-wave coupling and corrections associated with the longitudinal variation of the propagation operator. Square-root propagation formulations have also been developed for media with spatially varying gain or loss \cite{Ratowsky1992Gain}. The complex refractive index is
\begin{equation}
n(x,z)=n_{\rm wg}(x)+f(x)\bigl[\Delta n_r\cos(qz)+i\Delta n_i\cos(qz+\phi)\bigr],
\label{eq:index}
\end{equation}
where the mask $f(x)$ extends over the entire gap. The physical parameters are given in a caption of Fig.~\ref{fig:paraxialfield}.

\Needspace{11\baselineskip}
The $u_A(x)$ and $u_B(x)$ denote normalized modes of the isolated waveguides $A$ and $B$. For weak interguide overlap, they form an approximately orthogonal localized basis; strictly, modes calculated for two different isolated-guide operators are not exactly orthogonal. The overlap factors $F_{jk}=\int u_j^* f u_k\,dx$ describe both off-diagonal and diagonal responses to the modulation. To the leading order:
\begin{subequations}\label{eq:projcouple}
\begin{align}
m_{r,i}&\simeq -\frac{2k_0^2 n_b}{\beta_A+\beta_B}\,\Delta n_{r,i}F_{AB},\\
d_{j,r/i}&\simeq-\frac{k_0^2 n_b}{\beta_j}\,\Delta n_{r,i}F_{jj},\quad j=A,B.
\end{align}
\end{subequations}
The resulting projected equations contain diagonal modulation,
\begin{equation}
i\frac{d}{dz}\begin{pmatrix}A\\B\end{pmatrix}
=\begin{pmatrix}-\Delta\beta/2+d_A(z)&m(z)\\m(z)&\Delta\beta/2+d_B(z)\end{pmatrix}
\begin{pmatrix}A\\B\end{pmatrix}.
\label{eq:general2}
\end{equation}
The full projection includes the quadratic term in the complex-index perturbation. Unlike the minimal model, Eq.~\eqref{eq:original}, the resulting equations contain modulated diagonal terms, because the same gap modulation overlaps each individual guided mode. 

\subsection{Spatial conversion and quantitative comparison}
The wide-angle BPM propagates the forward field with a split-step scheme. Grid, step-size, and transverse-window convergence were checked; the resulting changes in transfer coefficients were below $4\times10^{-4}$ relative to the reference calculation. The guided-mode powers are obtained by projection, $|c_j(z)|^2=|\int u_j^*(x)\psi(x,z)\,dx|^2$, allowing the spatial fields to be compared directly with the coupled-mode predictions.

The field maps in Fig.~\ref{fig:paraxialfield} show the directional conversion directly: for input in $A$, most of the field remains in $A$ and the transfer to $B$ is strongly suppressed; for input in $B$, a much stronger field builds up in $A$. The linear plots show the dominant field, while the logarithmic plots make the weak transfer channel visible.

Figure~\ref{fig:paraxialpower} provides the quantitative comparison for a particular simulated case. At the output, BPM gives $T_{A\leftarrow B}\simeq9.6$ and $T_{B\leftarrow A}\simeq10^{-3}$, or about 40~dB contrast. The two-mode model with diagonal modulation predicts $9.7$ and $1.0\times10^{-3}$, within approximately 1\% in both channels. Omitting those diagonal terms gives $7.3$ and $7.5\times10^{-4}$, underestimating the transmitted powers by about 24\%. Thus the spatial calculation confirms the directional Fourier mechanism. The absolute transferred power, however, depends appreciably on the diagonal modulation induced by the same interface perturbation. Physically, the modulation changes not only the coupling between the waveguides, but also the propagation of light inside each waveguide separately. These diagonal terms alter the phase accumulated by each mode and, when imaginary, its gain or loss. Therefore they can affect the final conversion even when the spatial field remains well confined to the two guided modes.

\subsection{Directionality and nonguided-mode correction}
\begin{figure*}[!t]
\centering
\includegraphics[width=.74\textwidth]{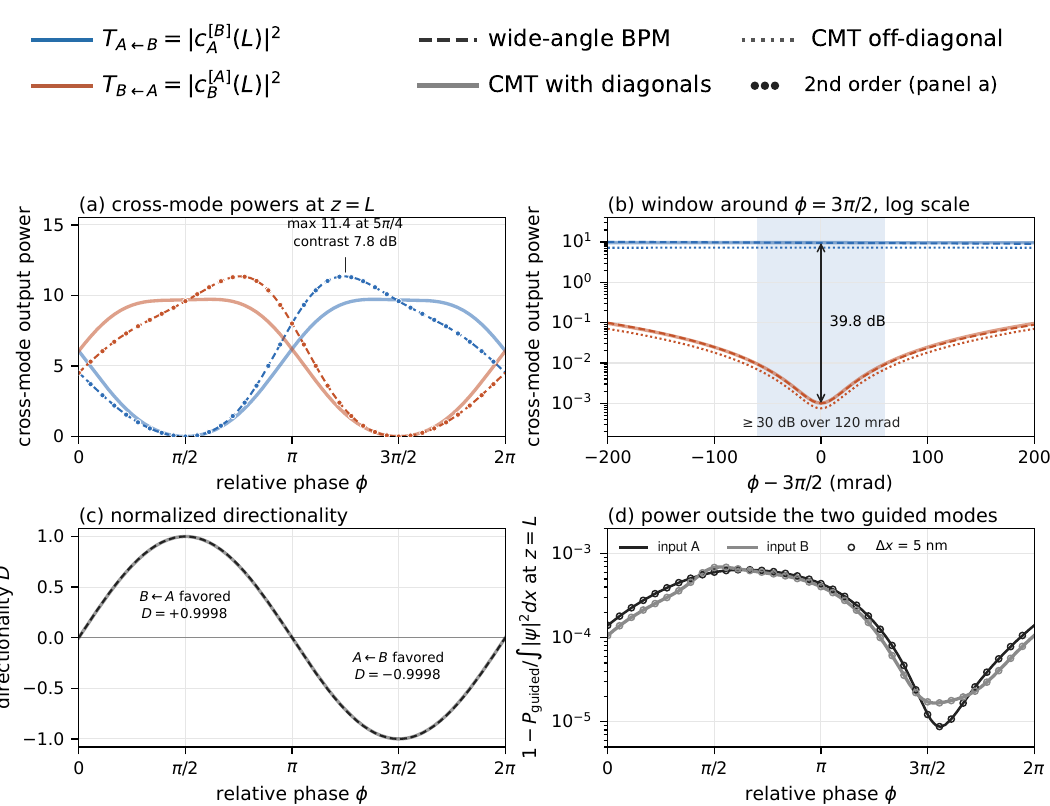}
\caption{Phase dependence of the 129-period coupler: (a) two cross-mode powers; (b) expanded window around $3\pi/2$; (c) directionality $D$; (d) fraction of output power outside the two guided modes. The phase of maximum transferred power differs from the phase of maximum conversion contrast. The second-order correction is shown in panel (a). Other parameters are as in Fig.~\ref{fig:paraxialfield}.}
\label{fig:para_map}
\end{figure*}

For either unit-power input, the output cross-mode coefficients $T_{B\leftarrow A}=|c_B^{[A]}(L)|^2$ and $T_{A\leftarrow B}=|c_A^{[B]}(L)|^2$ define
\begin{equation}
D=\frac{T_{B\leftarrow A}-T_{A\leftarrow B}}{T_{B\leftarrow A}+T_{A\leftarrow B}}.
\label{eq:direct_metric}
\end{equation}
At $\phi=3\pi/2$, $D\simeq-0.9998$, corresponding to approximately 40~dB conversion contrast. The contrast exceeds 30~dB over a 120-mrad interval, but the phase maximizing absolute transfer is different: at about $\phi=5\pi/4$, $T_{A\leftarrow B}\simeq11.4$ and the contrast is only 7.8~dB (Fig.~\ref{fig:para_map}).

Away from the one-sided phase, the two-guided-mode prediction differs from BPM by as much as 31\% in absolute transfer power, even though the normalized directional contrast remains close. This behavior is consistent with an additional phase-dependent amplification caused by virtual coupling to nonguided transverse states. Eliminating these states perturbatively gives the second-order correction
\begin{equation}
\begin{aligned}
(\Delta B_{\rm eff})_{jl}={}&s_+s_-\sum_{\nu\notin G}K_{j\nu}K_{\nu l}\\
&\times\left[\frac{1}{\beta_l-\beta_\nu+q}+\frac{1}{\beta_l-\beta_\nu-q}\right],
\end{aligned}
\label{eq:continuum}
\end{equation}
where $K_{\mu\nu}=k_0^2F_{\mu\nu}/(\beta_\mu+\beta_\nu)$, $s_\pm\simeq2n_b\Delta n_\pm$, and $\Delta n_\pm=(\Delta n_r+i\Delta n_i e^{\pm i\phi})/2$. Including the second-order correction substantially improves the agreement with BPM over the considered phase range. The correction is specific to the present waveguide geometry, and its accuracy should not be assumed for other structures.

\section{Discussion and conclusions}

The described effect in simple terms could be described by a catalysis analogy. The choice of seeding input channels can "switch" the amplification rate for the favored channel. We think of it as a sort of "catalysis" of signal gain. Typically, this is facilitated by manipulating not the input ports, but the the gain itself. Controlling small signals (seeds) is practically much more easy that controlling the gain systems. Conceptually, this is an exotic effect, but the interesting part is the non-triviality of when it occurs.

The highest converted power and the strongest directional contrast occur at different modulation phases in the BPM structure. This separation is an important design choice, rather than a numerical inconsistency. The present forward-propagation calculation establishes directional modal conversion; backward reflection, carrier dynamics, gain saturation, and fabrication tolerance remain outside its scope.

We have considered a semiconductor structure, where relatively strong gain--loss modulation can, in principle, build up sufficient coupling over a length of only about 3~mm. The model does not yet demonstrate a fabricated device. The required length is not fixed by the number of QPM periods alone. In the simplest resonant approximation it is mainly the accumulated coupling $mL$ that matters, provided the relative modulation amplitudes and the QPM detuning are also suitably maintained. A weaker modulation can therefore be compensated by a longer device.

This scaling also suggests looking at more weakly amplifying materials, for example rare-earth-doped YAG waveguides. If the effective resonant coupling were about 30 times weaker, the same accumulated coupling would require roughly 10~cm rather than 3~mm. With still weaker coupling, the interaction might need to extend over several tens of centimetres or more. These are only scaling estimates, not predictions for a YAG device. Such a realization would require suitable longitudinal index and gain--loss modulations, as well as sufficiently accurate phase matching over the larger distance.

In summary, a single complex-modulated interface between two waveguides already permits strongly directional QPM conversion without breaking Lorentz reciprocity. The two resonant Fourier channels explain the mechanism, while the spatial BPM calculation demonstrates about 40~dB conversion contrast in a semiconductor structure. For quantitative design, diagonal modulation and, when necessary, contributions from nonguided states must also be included.

\begin{acknowledgments}
K.S. acknowledges support from the Research Council of Lithuania (LMTLT), under the Lithuania–Taiwan bilateral
project, agreement No. S-LT-TW-26-14. C.C. acknowledges support from the National Science and Technology Council (NSTC), Taiwan, R.O.C., under the Taiwan-Lithuania bilateral project, agreement No. NSTC-115-2923-M-239-001-MY2. D.G. and I.M. acknowledge the ``Universities' Excellence Initiative'' programme by the Ministry of Education, Science and Sports of the Republic of Lithuania under the agreement with the Research Council of Lithuania (project No.\ S-A-UEI-23-6). K.S. also acknowledges support from the Spanish Ministry of Science and Innovation (MCIN/AEI) under Grant PID2022-138321NB-C21.
\end{acknowledgments}

\end{document}